\documentclass[prl,reprint,superscriptaddress,nobibnotes,amsmath,amssymb,aps]{revtex4-2}
\usepackage[T1]{fontenc}
\usepackage[utf8]{inputenc}
\usepackage{graphicx,bm,booktabs}
\usepackage{microtype}
\usepackage[colorlinks=true,linkcolor=blue,citecolor=blue,urlcolor=blue]{hyperref}
\usepackage{mathtools}
\usepackage{bm}
\usepackage{amsmath}
\usepackage[bb=dsserif]{mathalpha}
\hypersetup{pdftitle={Variational committor learning in phase space}}
\newcommand{\xx}{\mathbf{x}}
\newcommand{\vv}{\mathbf{v}}
\newcommand{\dd}{\mathrm{d}}
\newcommand{\E}{\mathbb{E}}
\newcommand{\PP}{\mathbb{P}}
\newcommand{\Tc}{\mathcal{T}}
\newcommand{\Pst}{P_\tau^{\mathrm{stop}}}
\newcommand{\Psym}{P_\tau^{\mathrm{sym}}}
\newcommand{\Gex}{\Gamma^{\mathrm{exit}}}
\newcommand{\Gin}{\Gamma^{\mathrm{in}}}
\newcommand{\nnu}{\mathbf{n}}
\newcommand{\Wn}{\mathbf{W}}

\newcommand{\IL}{\mathcal{I}_{\mathcal{L}}}

\makeatletter
\def\paragraph{%
  \@startsection
    {paragraph}%
    {4}%
    {\parindent}%
    {\z@}%
    {-0.01pt}%
    {\normalfont\normalsize\itshape}%
}
\def\@runin@tos@paragraph#1#2{#1#2---}%          % \paragraph*
\def\@runin@to@paragraph#1#2#3{#1#2#3---}%       % \paragraph
\makeatother
\begin{document}
\title{Revealing inertial effects with variational committor learning in phase space}

\author{Radu A. Talmazan}
\email{radu.talmazan@univ-lorraine.fr}
\affiliation{Laboratoire de Physique et Chimie Th\'eoriques, Unit\'e Mixte de Recherche n$^\circ$7019,
Universit\'e de Lorraine, 54506 Vand\oe uvre-l\`es-Nancy cedex, France}
\author{Alberto Meg\'ias}
\email{alberto.megias@upm.es}
\affiliation{Complex Systems Group and Department of Applied Mathematics, Universidad Polit\'ecnica de Madrid,
E-28040 Madrid, Spain}
\author{Christophe Chipot}
\email{chipot@illinois.edu}
\affiliation{Laboratoire de Physique et Chimie Th\'eoriques, Unit\'e Mixte de Recherche n$^\circ$7019,
Universit\'e de Lorraine, 54506 Vand\oe uvre-l\`es-Nancy cedex, France}
\affiliation{Department of Biochemistry and Molecular Biology, University of Chicago, Chicago, Illinois, USA}
\affiliation{Theoretical and Computational Biophysics Group, Beckman Institute, and Department of Physics,
University of Illinois at Urbana-Champaign, Urbana, Illinois, USA}
\begin{abstract}
When inertia matters, the committor depends on velocities as well as on configurations. We show
that time-symmetric variational objectives suppress the part of the committor that changes sign
under velocity reversal, although this part alone carries the reactive flux. We introduce a
phase-space committor network that retains it and learns, without supervision, from
enhanced-sampling trajectories corrected for the biasing force. It yields the isomerization rate
of alanine dipeptide and the transmission coefficients of an S$_{\mathrm{N}}$2 reaction in
implicit and explicit water, capturing the reduction by solvent friction predicted by
Grote--Hynes theory. This approach targets reactions the rates of which are set by dynamical recrossing.
\end{abstract}

\maketitle

\paragraph*{Introduction}Transition-path theory~\cite{DellagoBolhuisChandler1998TPS,E2006TPT,Metzner2009TPT} expresses reaction mechanisms
and rates through the committor~\cite{Onsager1938}, defined as the probability that a trajectory from a
given phase-space point reaches the product basin, $B$, before the reactant basin, $A$. Most approaches to its
determination assume overdamped dynamics, for which the committor depends solely on the configuration of
the system. With inertia, however, changing the initial velocity at fixed configuration can markedly alter
this probability~\cite{MetznerSchutteVandenEijnden2006Examples}. Inertial effects are expected in gas-phase
reactions~\cite{Courtney1985}, in low-viscosity or weakly polar
solvents~\cite{Velsko1983,Courtney1985,Hasha1981,Hasha1982}, in the Kramers turnover
regime~\cite{Kramers1940Brownian}, where the transmission coefficient, $\kappa$, deviates significantly from
its transition-state theory (TST) value, in transfers of light nuclei, and in bimolecular reactions, the
solvent cage of which relaxes slowly relative to the barrier crossing, as in the nucleophilic substitution
(S$_{\mathrm{N}}$2) reaction studied
here.

Machine learning (ML) has enabled the determination of committors in high-dimensional configuration spaces, by
minimizing the Dirichlet
energy~\cite{KhooLuYing2019NeuralCommittor,RotskoffMitchellVandenEijnden2022ActiveImportanceSampling,KangTrizioParrinello2024CommittorSampling},
quadratic forms of the transition
kernel~\cite{LiKhooRenYing2022SemigroupCommittor,ChenRouxChipot2023VariationalCommittorNetworks,MegiasEtAl2025CommittorConsistentPathways},
or residuals of the committor
equation~\cite{StrahanFinkelDinnerWeare2023StoppedResidualLearning,YuanShahBentzCameron2024UnderdampedCommittorControl}.
These approaches need data rich in transitions, which are rare events, and are, therefore, usually coupled
with enhanced sampling, which biases the dynamics. Unbiased observables are then recovered by
reweighting~\cite{TiwaryParrinello2013MetadynamicsDynamics,WuPaulWehmeyerNoe2016TRAM,RogalEtAl2010ReweightedPathEnsemble,DonatiHartmannKeller2017Girsanov,KieningerKeller2021PathRatios,WangWuOlsson2025MarginalGirsanov,MitchellRotskoff2024CommittorRates},
or kinetic quantities are estimated from short, unbiased trajectories by Galerkin projection, inexact kernel
iteration, or temporal-difference (TD)
learning~\cite{ThiedeGiannakisDinnerWeare2019Galerkin,StrahanEtAl2023InexactIteration,Sutton1988,ChengWeare2024TDRareEvents,WeareDinner2026KineticsReview}.
Inertia has been included by fitting velocity-dependent committors along prescribed reaction
coordinates~\cite{Peters2012InertialLikelihood}, by solving the committor equation numerically in phase
space~\cite{YuanShahBentzCameron2024UnderdampedCommittorControl,LiLiuZhou2026UnderdampedCommittor}, or
through a first-order perturbative scheme~\cite{SinghLimmer2023TransitionPathEnsembles}. Variational
learning in phase space, however, has received far less attention than in configurational space.

One can naively think that including the velocities as network inputs is enough. Here, we show that
time-symmetric learning objectives can yield committors invariant under velocity reversal, and the
reactive flux arises exclusively from the component of the committor that changes sign upon
reversal~\cite{E2006TPT,Chandler1978Isomerization}. With this in mind, we introduce a phase-space committor
network (PSCN) and two variational schemes to train it---one derived from a finite time-lag description of
the equilibrium dynamics, extending the variational committor network
(VCN)~\cite{ChenRouxChipot2023VariationalCommittorNetworks}, and one based on the infinitesimal generator of
the underdamped Langevin dynamics. By explicitly correcting for the biasing force, we extend TD learning to
enhanced-sampling trajectories without path reweighting. We assess the PSCN on the M\"uller--Brown (MB) and
triple-well (TW) potentials, low-dimensional tests with inexpensive and well-known reference committors
(see 
Refs.~\cite{MetznerSchutteVandenEijnden2006Examples,KhooLuYing2019NeuralCommittor,LiKhooRenYing2022SemigroupCommittor,KangTrizioParrinello2024CommittorSampling,MegiasEtAl2025CommittorConsistentPathways}),
on the conformational transition of N-acetyl-N$'$-methylalanylamide (NANMA) in vacuum, a standard benchmark
usually described by a configurational committor~\cite{BolhuisDellagoChandler2000ReactionCoordinates},
the rate of which can be checked against unbiased molecular dynamics, and on the S$_{\mathrm{N}}$2 of bromomethane by chloride in implicit and explicit water, where barrier recrossing
lowers $\kappa$ below its TST value and inertia is expected to matter.

\paragraph*{Underdamped Langevin dynamics and velocity reversal}We consider the underdamped
Langevin dynamics
\begin{equation}
\left\{
\begin{array}{lll}
\dd\xx_t&=&\vv_t\,\dd t,\\
\dd\vv_t&=& \displaystyle
-\gamma\vv_t\,\dd t-\frac1m\nabla U(\xx_t)\,\dd t+\sqrt{\frac{2\gamma k_BT}{m}}\,\dd\Wn_t ,
\label{eq:sde}
\end{array}
\right.
\end{equation}
with mass $m$, friction $\gamma$, potential energy $U$, temperature $T$ and a $d$-dimensional
Wiener process $\Wn_t$. Phase-space points $w=(\xx,\vv)\in W=\mathbb{R}^{2d}$ have the equilibrium density
$\rho_{\rm eq}(w)=Z^{-1}\exp\{-\beta[U(\xx)+\frac12m|\vv|^2]\}$, with $\beta=(k_BT)^{-1}$, which is
invariant under the action of the velocity-reversal operator $R$, $Rf(\xx,\vv)=f(\xx,-\vv)$. Given reactant and product basins $A$ and $B$, with transition region $\Omega=W\setminus(A\cup B)$, first hitting times
$\Tc_A$ and $\Tc_B$, and $\Tc=\min(\Tc_A,\Tc_B)$, the forward committor is defined as
$q^+(w)=\PP_w[\Tc_B<\Tc_A]$, with $q^+|_A=0$ and $q^+|_B=1$.

\paragraph*{Variational learning with finite time lag}Under equilibrium conditions, reversing the direction of time in underdamped Langevin
dynamics requires reversing the velocities. We can treat the transition process between states as a discrete-time Markov process by discretizing time in terms of a time-lag $\tau$. Hence, we can define $P_\tau$ as the \emph{discrete} transition operator
at time lag $\tau$. Generalized detailed balance~\cite{Risken1996FokkerPlanck} implies that
$P_\tau^*=RP_\tau R$,
where $P_\tau^*$ is the adjoint of $P_\tau$ with respect to the equilibrium inner
product $\langle g,f\rangle_{\rm eq}\coloneqq\int\dd w\,\rho_{\rm eq}(w)g(w)f(w)$.

Consider now the squared-increment functional commonly employed in variational
approaches to learning the committor~\cite{ChenRouxChipot2023VariationalCommittorNetworks,MegiasEtAl2025CommittorConsistentPathways}. For pairs of phase-space points sampled along
uninterrupted equilibrium trajectories,
\begin{align}
\mathcal{I}_1[f]&=\frac{1}{2\tau}\E[(f(w_\tau)-f(w_0))^2]\nonumber\\
&=\frac1\tau\langle f,(I-\Psym)f\rangle_{\rm eq},
\label{eq:I1}
\end{align}
where $\Psym=\tfrac12(P_\tau+P_\tau^*)$ is the symmetric part of the transition operator. Hence, minimizing $\mathcal{I}_1[f]$ subject to the boundary conditions $f|_A=0$ and $f|_B=1$
yields
$(I-\Psym)f=0\quad\text{in }\Omega$.
The same equation follows from the symmetric two-function action---see Supplemental Material (SM), Sec.~S2\,A. Since $R\Psym R=\Psym$ and both basins are invariant
under velocity reversal, $f$ and $Rf$ satisfy the same boundary-value problem.
Uniqueness of the solution, therefore, implies that
$f(\xx,\vv)=f(\xx,-\vv)$,
irrespective of the time lag, $\tau$. Even when velocities are supplied as network
inputs, a unique minimizer in a function class closed under $R$ cannot distinguish
between opposite velocities at a given configuration. The SM (Sec.~S2\,A) gives the proof and a four-state Markov chain, wherein
symmetrization erases the difference between opposite velocities. This is consistent with the observation that the steady-state flux in phase space could not be cast into a quadratic, correlation-function-like variational principle, which was obtained only after projection onto collective variables~\cite{Roux2021StringSwarmsCommittor}.

To quantify the error introduced by this symmetry, we decompose the forward committor
into its even and odd components under velocity reversal,
$q_{\rm e}=\tfrac12(q^++Rq^+),\  q_{\rm o}=\tfrac12(q^+-Rq^+)$.
For any probability measure, $\eta$, invariant under velocity reversal, these two
components are orthogonal. Consequently, any predictor $f$ invariant under velocity
reversal satisfies
\begin{equation}
\|f-q^+\|_\eta^2=\|f-q_{\rm e}\|_\eta^2+\|q_{\rm o}\|_\eta^2.
\label{eq:odd-bound}
\end{equation}
Thus, $\|q_{\rm o}\|_\eta$ bounds the error of any velocity-even predictor from below, whatever
the capacity of the network. At large friction, $q_{\rm o}\simeq\gamma^{-1}\vv\cdot\nabla_\xx q_0$, with $q_0(\xx)$ the overdamped committor~\cite{SinghLimmer2023TransitionPathEnsembles}.We learn $q_{\rm o}$ directly, without assuming that velocities relax faster than the configuration.

To retain the dependence of the committor on the
direction of motion, we consider the dynamics stopped upon reaching either basin first.
Let $\overline{w_\tau}=w_{\tau\wedge\Tc}$, where $\tau\wedge\Tc = \min(\tau, \Tc)$, denote the stopped phase point, and $\Pst$ the
corresponding transition operator. By the strong Markov property (see Ref.~\cite{KaratzasShreve1988}), the forward committor
satisfies
$\Pst q^+=q^+$
for any time lag $\tau>0$, and is the unique bounded solution subject to the prescribed
boundary conditions. Hence, we learn the committor by minimizing the residual functional
\begin{equation}
I_{\rm res}[f]=\int_\Omega\dd w\,\mu(w)\,r_f(w)^2,\quad r_f(w)=\Pst f(w)-f(w),
\label{eq:Ires}
\end{equation}
the only zero of which is $q^+$, for any sampling density $\mu$ positive in $\Omega$.
Since a single sampled increment also carries its conditional variance, we
estimate $r_f^2$ from two or more independent stopped trajectories per phase point
(SM, Sec.~S1). This residual assumes unbiased dynamics; we relax this assumption below.
%\textcolor{blue}{Explain this afterwards?} We obtain an unbiased estimate of this quantity using two independent trajectories initiated from the same phase point.

\paragraph*{Infinitesimal-generator variational approach} We now introduce the variational approach from the generator of the stochastic dynamics of Eq.~\eqref{eq:sde}, $\mathcal{L}$, as an alternative to the finite time-lag methodology. This generator has Hamiltonian, $\mathcal{L}_H$, and dissipative contributions, $\mathcal{L}_D$, that is,
\begin{align}
\mathcal{L}&=\underbrace{\vv\cdot\nabla_\xx-\frac1m\nabla_\xx U\cdot\nabla_\vv}_{\mathcal{L}_H}\underbrace{-\,\gamma\vv\cdot\nabla_\vv+\frac{\gamma k_BT}{m}\Delta_\vv}_{\mathcal{L}_D} .
\label{eq:generator}
\end{align}
In the limit $\tau\to0^+$, symmetrization of the transition operator eliminates the
Hamiltonian contribution (SM, Sec.~S2~B). Both contributions are retained upon minimizing the
squared residual of the backward Kolmogorov equation~\cite{YuanShahBentzCameron2024UnderdampedCommittorControl},
$\IL[f]=\int_\Omega\dd w\,\mu(w)\,[\mathcal Lf(w)]^2$,
where $\mu$ is a strictly positive sampling density in $\Omega$.

For the underdamped dynamics, the boundary conditions depend on the direction of motion.
Let $\nnu$ denote the unit normal to the boundary of the transition region, pointing
into either basin. We distinguish between the outgoing and incoming portions of the
boundary, defined by $\Gex=\{\vv\cdot\nnu>0\}$ and $\Gin=\{\vv\cdot\nnu<0\}$,
respectively. The forward committor solves the following boundary problem
\begin{equation}\label{eq:bvp}
\left\lbrace
\begin{aligned}
\mathcal Lq^+&=0 &&\text{in }\Omega,\\
q^+&=0 &&\text{on }\Gex_A,\\
q^+&=1 &&\text{on }\Gex_B,
\end{aligned}
\right.
\end{equation}
with no boundary condition imposed on $\Gin$~\cite{Lelievre2022Kinetic}. The $A$ and $B$ subscripts in Eq.~\eqref{eq:bvp} refer to the outgoing surfaces on the basins. We enforce the exit conditions through a penalty on the traces from $\Omega$ and
minimize
\begin{equation}
\IL^\lambda[f]=\IL[f]+\lambda\int_{\Gex}\dd\sigma\,\big|f-\mathbb{1}_B\big|^2 ,
\label{eq:IL-penalty}
\end{equation}
with $\lambda>0$, a sampling measure $\sigma$ with full support on $\Gex$, and
$\mathbb{1}_B$ the indicator function of $B$. Under the assumptions of Sec.~S2\,B of the
SM, the forward committor is the unique zero of $\IL^\lambda$. In practice, minimizing $\IL^\lambda$ directly on phase-space points from the WTM-eABF~\cite{FuShaoCaiChipot2019WTMEABF} trajectories of NANMA yielded nearly velocity-even networks with a much smaller sampled loss than the PSCN, so that a small residual need not imply a small committor error (SM, Sec.~S6\,E). We, therefore, impose the generator through a TD scheme, implicit generator TD, introduced below.

\begin{figure*}[t]
\includegraphics[width=\textwidth]{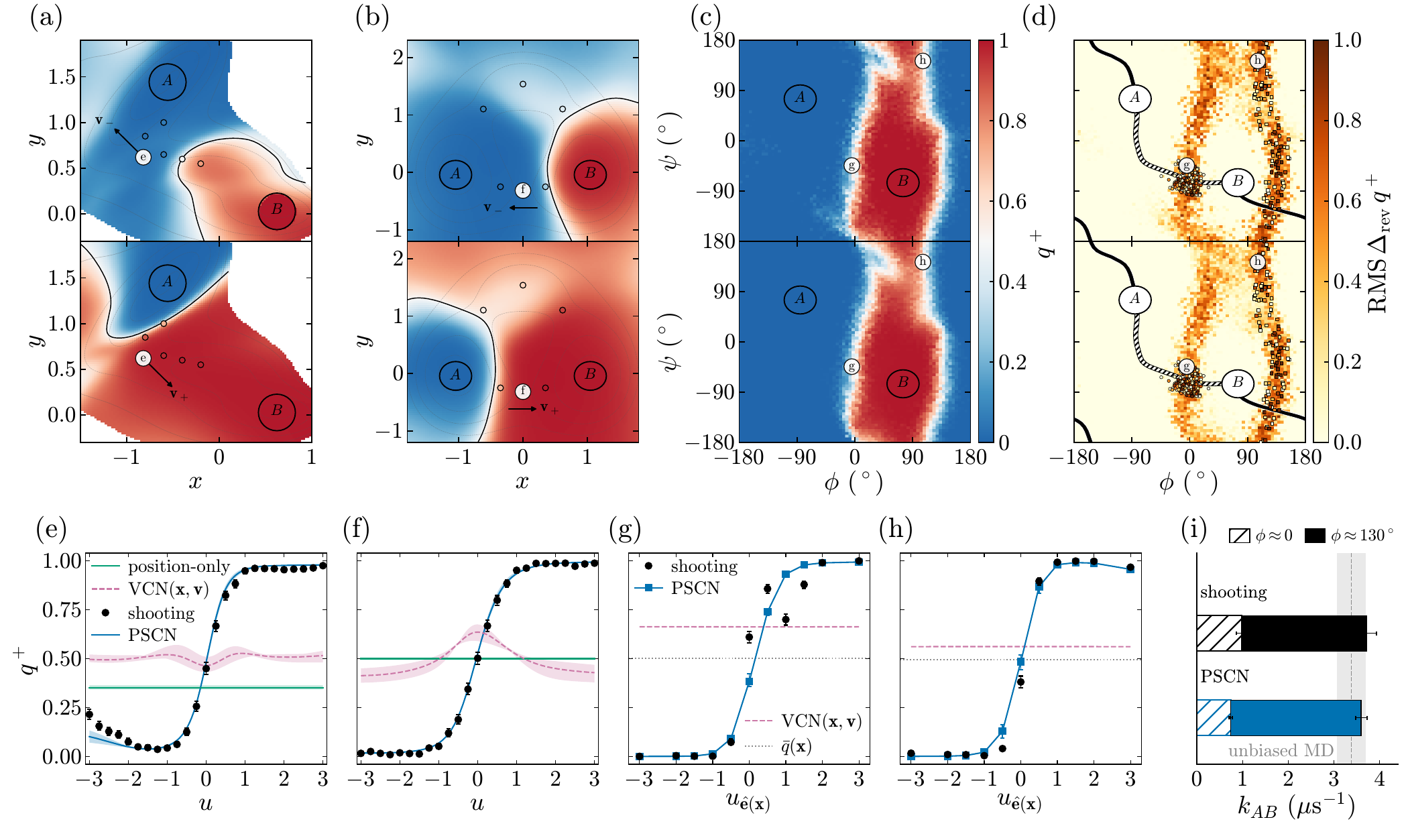}
\caption{{\bf Phase-space committors and kinetics.} (a,b)~PSCN committor $q^+$ for the MB
and TW potentials at velocity shifts $u=\mp2$ thermal standard deviations along the
arrows (top, bottom); black curves: $q^+=1/2$. (c)~NANMA committor from shooting (top) and the
PSCN (bottom) in $5^\circ$ bins of $(\phi,\psi)$. (d)~RMS change of the NANMA committor upon
velocity reversal, from shooting (top, binomial noise removed) and the PSCN (bottom); ribbons:
the $\phi\approx0$ (hatched) and $\phi\approx130^\circ$ (filled) transition channels.
(e--h)~$q^+$ versus the velocity shift $u$ along the arrows (e,f) or along the fitted direction
$\hat{\mathbf e}(\xx)$ (g,h), with the orthogonal components fixed, at the configurations
labeled in (a--d). Circles: shooting with 95\% Wilson limits~\cite{Wilson1927}; blue: PSCN;
green (e,f): position-only residual; dashed pink: VCN with velocity inputs
[VCN$(\xx,\vv)$]; grey dotted (g,h): $\bar q(\xx)$. (i)~NANMA rate constant $k_{AB}$ by channel, against unbiased MD (grey band,
$\pm1$ standard error). Networks: mean over three seeds; bands and caps: range over seeds.}
\label{fig:systems}
\end{figure*}

\paragraph*{Learning from biased trajectories}Enhanced sampling biases both the
distribution of phase-space points and the dynamics between them. The first enters
equilibrium averages, such as rates, which we recover with the weights
$s(w)\propto\rho_{\rm eq}(w)/\pi_0(w)$ of the sampled density $\pi_0$, given for
extended-coordinate biases by the corrected $z$-averaged restraint (CZAR)
estimator~\cite{LesageLelievreStoltzHenin2017CZAR}. The second affects only the
finite-time-lag formulation, which compares a phase-space point with its future along the
recorded trajectory. The generator acts on single phase-space points with the physical
forces, and is not affected.

For the finite-time-lag formulation, we subtract the work of the biasing force,
$\mathbf F_t^{\rm bias}$, from the increment of the trial
function~\cite{NuskenRichter2023DiffusionLoss,CaiHeMargolis2026DeepMartNet,PigeonStoltzLelievre2026CommittorObjectives},
\begin{align}
\widetilde\delta_f={}&f(\overline{w_\tau})-f(w_0)-\int_0^{\tau\wedge\Tc}\dd t\,\frac1m\mathbf F_t^{\rm bias}\cdot\nabla_\vv f(w_t).
\label{eq:corrected-increment}
\end{align}
For a smooth $f$ with the exit values of Eq.~\eqref{eq:bvp}, the It\^o formula gives
\begin{equation}
\E_{\rm bias}[\widetilde\delta_f\mid\mathcal F_0]=\E_{\rm bias}\left[\int_0^{\tau\wedge\Tc}\,\dd t\mathcal Lf(w_t)\,\middle|\,\mathcal F_0\right],
\label{eq:corrected-mean}
\end{equation}
where $\mathcal F_0$ is the history of the simulation up to $w_0$. Since
$\mathcal Lq^+=0$ in $\Omega$, the corrected increment has zero mean for the
physical committor, for static and adaptive biases alike, provided that the bias force
depends only on the past of the simulation.

Each recorded frame has a single future, so we use TD learning~\cite{Sutton1988}: The network $f_\theta$ regresses on the target
$y=f_{\bar\theta}(w_0)+\widetilde\delta_{f_{\bar\theta}}$, where the parameters
$\bar\theta$ of the target network~\cite{MnihEtAl2015DQN} follow an exponential
moving average of $\theta$~\cite{LillicrapEtAl2015DDPG}. If the network can
represent $q^+$, it is a fixed point of the expected update for any bias history,
lag distribution, or sampling law, although convergence is not guaranteed for
nonlinear networks~\cite{Baird1995ResidualAlgorithms,TsitsiklisVanRoy1997TD}.

For the generator formulation, implicit generator TD regresses
$f_\theta-h\mathcal{L}f_\theta$ at each frame on $f_{\bar\theta}$, with a step $h$
and the exit traces regressed on 0 and 1. Its exact step,
$(1-h\mathcal{L})^{-1}f_{\bar\theta}$, averages $f_{\bar\theta}$ over an
exponentially distributed time of mean $h$, so $q^+$ is a fixed point for every
$h$, and no biasing-force correction is needed (SM, Sec.~S3\,D).

\begin{figure*}[t]
\includegraphics[width=\textwidth]{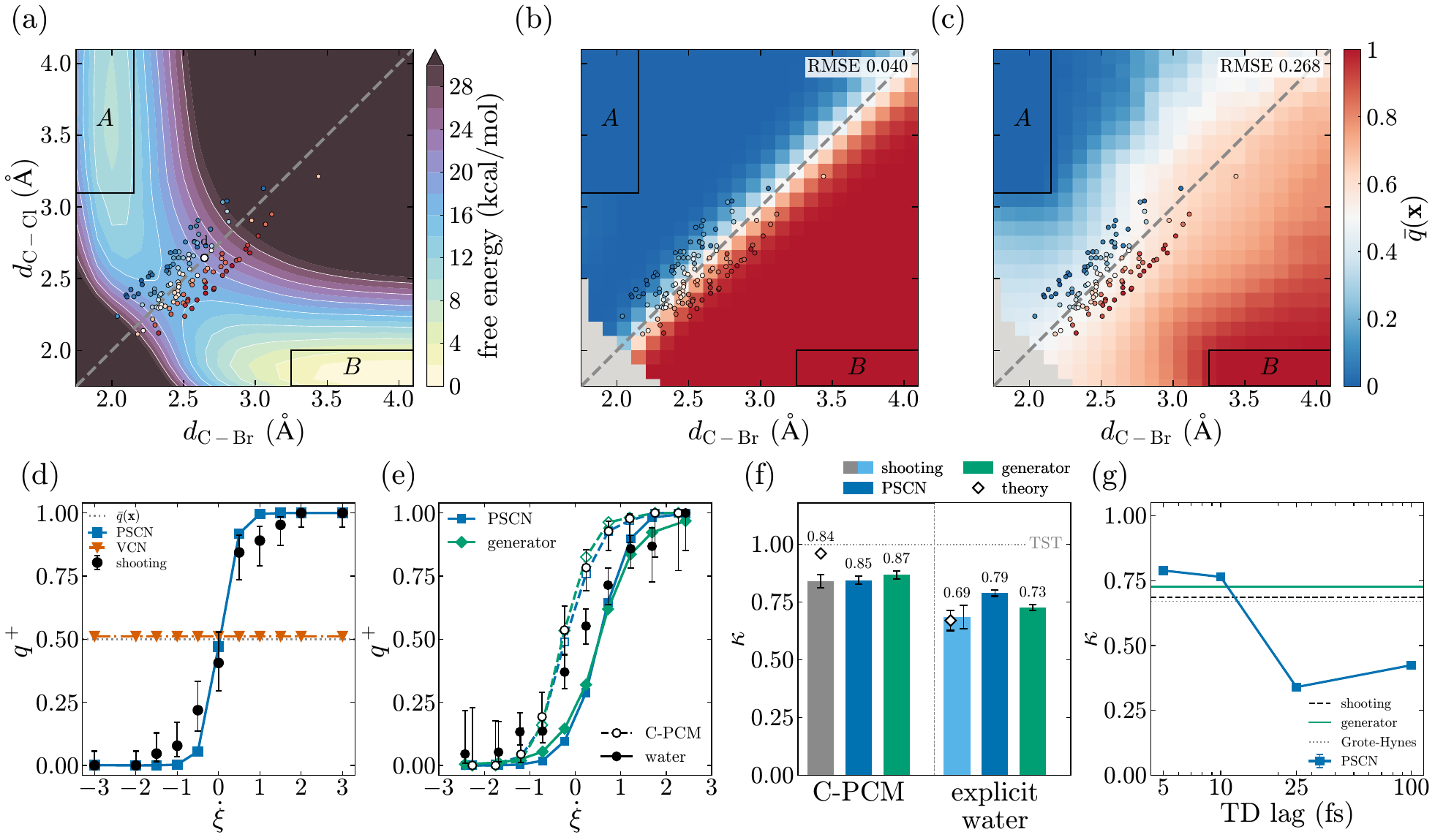}
\caption{{\bf S$_{\mathrm{N}}$2 in implicit and explicit water.} (a)~C-PCM free energy from CZAR,
with the basins (boxes), $\xi=0$ (dashed) and the configuration of (d) (white disk). (a--c)~Points:
$\bar q(\xx)$ from shooting at 120 barrier configurations. (b,c)~$\bar q(\xx)$ of the PSCN and the
VCN in 0.1~\AA\ bins (grey: fewer than 20 frames), with RMSEs at the points. (d)~Velocity scan at
fixed orthogonal velocity components. (e)~Committor versus $\dot\xi$ near the barrier in C-PCM
(open, dashed) and explicit water (filled, solid); in (d,e), $\dot\xi$ is in units of its thermal standard deviation.
(f)~Transmission coefficients from opposite-velocity pairs: shooting, PSCN and implicit generator TD
(bars, left to right); diamonds: Kramers (C-PCM) and Grote--Hynes (water) theory; dotted: TST.
(g)~PSCN transmission coefficient in water versus the TD lag, with shooting (dashed), implicit
generator TD (solid) and Grote--Hynes theory (dotted). Network results are the mean over three seeds (see Sec.~S8 of the SM); in water the
PSCN uses a 5~fs time lag in (e,f). Intervals: 95\% Wilson limits (d,e) and one standard error (f,g).}
\label{fig:sn2}
\end{figure*}

\paragraph*{Reaction rates and transmission coefficients}The reaction rate is the
flux of the committor through any dividing surface $\Sigma$ between the
basins~\cite{E2006TPT,Chandler1978Isomerization,Bennett1977Molecular} (SM, Sec.~S4\,B),
\begin{equation}
J_{AB}=\int_{\Sigma\times\mathbb{R}^d}\dd S\,\rho_{\rm eq}\,q^+\,(\vv\cdot\nnu_\Sigma)
=\int_{\Sigma\times\mathbb{R}^d}\dd S\,\rho_{\rm eq}\,q_{\rm o}\,(\vv\cdot\nnu_\Sigma),
\label{eq:flux-odd}
\end{equation}
with $\nnu_\Sigma$ the unit normal pointing towards $B$. Velocity reversal leaves
$\rho_{\rm eq}$ invariant and changes the sign of $\vv\cdot\nnu_\Sigma$, so the even part
of the committor carries no flux, and a velocity-even model predicts no reaction. The
rate constant is $k_{AB}=J_{AB}/\pi_A^-$, with $\pi_A^-$ the equilibrium probability
that $A$ was the last basin visited, and the transmission coefficient
$\kappa=J_{AB}/J_{AB}^{\rm TST}$ compares the rate with the one-way flux through
$\Sigma$ of TST.

\paragraph*{Results}We test the PSCN on the MB~\cite{MullerBrown1979} and
TW~\cite{MetznerSchutteVandenEijnden2006Examples} potentials, on NANMA (alanine
dipeptide) in vacuum, and on the S$_{\mathrm{N}}$2 reaction in C-PCM and explicit water,
with training frames from eABF and WTM-eABF simulations and reference committors from
independent shooting (End Matter; architectures, training and model selection in SM, Sec.~S8). For MB and TW, the PSCN reproduces the
velocity dependence of the committor from shooting (Fig.~\ref{fig:systems}(a,b,e,f)),
with RMSEs of 0.020--0.038, against 0.19--0.22 for the
VCN~\cite{ChenRouxChipot2023VariationalCommittorNetworks}. On opposite-velocity pairs,
the VCN with velocity inputs has RMSEs near the lower bound of Eq.~\eqref{eq:odd-bound}
for velocity-even predictors (Appendix~B). The biasing-force correction lowers the RMSE of
TD learning on biased frames from 0.15--0.28 to 0.031--0.061 (Appendix~B).

For NANMA, the PSCN has an RMSE of 0.147 on 520 independent phase-space points, well below the
bound of 0.271 for velocity-even predictors, and reproduces the change of the committor
upon velocity reversal with a correlation of 0.943 over the velocity-reversal map (Fig.~\ref{fig:systems}(d,g,h)). With
CZAR weights, it gives $k_{AB}=3.60\pm0.12\,\mu\mathrm{s}^{-1}$, in agreement with shooting
($3.71\pm0.22\,\mu\mathrm{s}^{-1}$) and $35.8\,\mu\mathrm{s}$ of unbiased MD
($3.38\pm0.31\,\mu\mathrm{s}^{-1}$) (Fig.~\ref{fig:systems}(i)), although it
underestimates the flux through the $\phi\approx0$ channel by 24\%.

For S$_{\mathrm{N}}$2 in C-PCM water, the PSCN reproduces the configurational committor
$\bar q(\xx)$ at 120 barrier configurations with an RMSE of 0.040, against 0.268 for the
VCN (Fig.~\ref{fig:sn2}(b,c)), and the phase-space committor with 0.098, below the bound
of 0.268 for velocity-even predictors. At $\bar q(\xx)=0.5$, raising $\dot\xi$, the velocity along the collective variable, from $-1$
to $+1$ thermal standard deviations (SDs) raises the committor from 0.08 to 0.89 (Fig.~\ref{fig:sn2}(d)). The
PSCN and implicit generator TD give $\kappa=0.85\pm0.02$ and $0.87\pm0.02$, against
$0.84\pm0.03$ from shooting and $\kappa_{\rm K}=0.96$ from Kramers
theory~\cite{Kramers1940Brownian} (Fig.~\ref{fig:sn2}(f)).

In explicit water, the committor depends less acutely on $\dot\xi$
(Fig.~\ref{fig:sn2}(e)), and shooting gives $\kappa=0.69\pm0.05$. Averaged over the
sampled dividing surfaces (SM, Sec.~S7\,D), Kramers theory with the static solvent
friction gives $\kappa_{\rm K}=0.37$, and Grote--Hynes
theory~\cite{GroteHynes1980StableStates} $\kappa_{\rm GH}=0.67\pm0.04$. From the solute
phase-space point alone, implicit generator TD gives $\kappa=0.73$, and the PSCN 0.79 and 0.76
at lags of 5 and 10~fs but 0.34 at 25~fs (Fig.~\ref{fig:sn2}(f,g)). Projecting onto the
solute introduces memory: The biasing-force correction removes the direct action of the
bias, but not the response of the solvent to the biased solute, which degrades the
time-lag-based PSCN at longer time lags (SM, Sec.~S7\,E). Implicit generator TD, which evaluates
the generator at single phase-space points, avoids this time-lag dependence at the cost of the
physical forces at every frame. Where all relevant degrees of freedom are resolved, the
two schemes are equally accurate (SM, Secs.~S6\,E and S7\,B). Both networks
underestimate the committor near the barrier (0.32 and 0.33 against 0.46), an error in
the even part that does not affect $\kappa$.

\paragraph*{Conclusions} Time-symmetric variational objectives cannot learn the part of the committor that is odd under velocity reversal, even with velocities as inputs, although this part alone carries the reactive flux. The PSCN retains it with two schemes, one based on the stopped dynamics at a finite time lag, and one on the generator of underdamped Langevin dynamics, and learns from enhanced-sampling trajectories through an exact correction for the biasing force.

The PSCN reproduces the velocity-dependent committors obtained from shooting for the MB
and TW potentials, and the isomerization rate of NANMA. In an S$_{\mathrm{N}}$2 reaction,
where inertia governs barrier recrossing, it recovers the transmission coefficient in
implicit water. In explicit water, the PSCN, at short time lags, and implicit generator TD
capture the reduction of $\kappa$ by solvent friction predicted by Grote--Hynes theory:
Implicit generator TD (0.73) lies within one SD of shooting ($0.69\pm0.05$),
and the PSCN at 5~fs (0.79) two SDs above it. The time-lag dependence of the PSCN points to the memory introduced by projecting the dynamics onto the solute. The two variational learning schemes trade cost for robustness. The time-lag-based PSCN needs neither physical forces nor second derivatives, whereas implicit generator TD removes the dependence on
the time lag that appears when the dynamics is projected onto a subset of degrees of freedom.

Committor learning has become a central component of ML approaches to
rare events, from enhanced sampling guided by the
committor~\cite{KangTrizioParrinello2024CommittorSampling} and machine-guided transition
path sampling~\cite{JungEtAl2023AIMMD} to the discovery of committor-consistent
pathways~\cite{MegiasEtAl2025CommittorConsistentPathways} and generative schemes that
combine diffusion models with committor-based selection of transition states, such as
Gen-COMPAS~\cite{TangEtAl2026GenCOMPAS}. These methods currently learn the committor in
configurational space. Replacing it with the PSCN would extend them to reactions in
which inertia shapes the mechanism, such as fast reactions in weakly coupled solvents,
gas-phase processes, and transfers of light particles, and would give access to rates
and transmission coefficients through the odd part of the learned committor.

\paragraph*{Acknowledgments}C.C. acknowledges support from the European Research Council (project 101097272 ``MilliInMicro''). R.A.T. acknowledges support from the AI for Science program of Anthropic through Claude credits. A.M. is thankful to Université de Lorraine and CNRS for their hospitality during his research stay. The authors thank Chenyu Tang for fruitful discussions.

\paragraph*{Data availability}The data that support the findings of this manuscript can be found in the GitHub repository: \url{https://github.com/amegiasf/PhaseSpaceCommittorNetwork}~\cite{PSCNRepository}.

\paragraph*{AI Use Disclosure}The authors used Claude (Anthropic) to verify the correctness of the derivations in Lean, and to check that the codebase is correct and follows the theoretical framework. All prompts, outputs, scientific claims, and conclusions were directed, independently checked, and verified by the authors, who take full responsibility for the manuscript.

% Before submission, complete the author-approved data availability statement
% and the APS disclosure of substantive AI assistance.
% APS requires all Supplemental Material references in the Letter bibliography.
%\makeatletter
%\immediate\write\@auxout{\string\citation{apsrev42Control}}
%\makeatother
%\nocite{KieningerGhysbrechtKeller2023GirsanovUnderdamped,ClopperPearson1934,VandenEijnden2008Milestoning,LeimkuhlerMatthews2013BAOAB,KingmaBa2015Adam,FiorinKleinHenin2013Colvars,ElfwingUchibeDoya2018SiLU,SmithTopin2019SuperConvergence,BranduardiGervasioParrinello2007PathCV,E2002String,Weigend2006CoulombFitting,DardenYorkPedersen1993PME,EssmannEtAl1995SPME,VanommeslaegheEtAl2010CGenFf, gertnerWilsonHynes1989SN2Water,DaiHePanBootsSong2017DualEmbeddings,DaiEtAl2018SBEED,Gaudilliere2014Dirichlet,Landim2019Dirichlet}
%\bibliographystyle{apsrev4-2}
\bibliography{references_prl}

\onecolumngrid
%\clearpage % Optional: starts End Matter on a fresh page

\section*{End Matter}
\twocolumngrid
\paragraph*{Appendix A: Systems and simulations}We run all molecular dynamics with
NAMD~\cite{PhillipsEtAl2020NAMD}. NANMA uses the CHARMM22 parameters without the CMAP
correction~\cite{MacKerellEtAl1998CHARMM22}. The S$_{\mathrm{N}}$2 reaction uses
BP86-D3(BJ)/def2-SVP
forces~\cite{Becke1988Exchange,Perdew1986Correlation,Perdew1986CorrelationErratum,Grimme2010D3,GrimmeEhrlichGoerigk2011Damping,WeigendAhlrichs2005Basis},
computed by ORCA~\cite{NeeseEtAl2020ORCA} at every step through the quantum-chemistry
interface of NAMD~\cite{MeloEtAl2018NAMDQuantum}, with the conductor-like polarizable
continuum model (C-PCM)~\cite{BaroneCossi1998CPCM} for implicit water, or with a hybrid
quantum-mechanical/molecular-mechanical model~\cite{WarshelLevitt1976QMMM} with 819
TIP3P waters~\cite{JorgensenEtAl1983TIP3P} for explicit water. NAMD integrates Langevin
dynamics of every atom with the Br\"unger--Brooks--Karplus
integrator~\cite{BrungerBrooksKarplus1984BBK} at 300~K, with a time step of 0.5~fs and
frictions of 1 (NANMA) and 5~ps$^{-1}$ (S$_{\mathrm{N}}$2).

We bias the dihedral angles $(\phi,\psi)$ of NANMA and the distances $d_{\rm C\text{-}Br}$
and $d_{\rm C\text{-}Cl}$ of S$_{\mathrm{N}}$2, with reaction coordinate
$\xi=d_{\rm C\text{-}Br}-d_{\rm C\text{-}Cl}$, by the extended-system adaptive biasing
force (eABF) with well-tempered metadynamics
(WTM-eABF)~\cite{DarvePohorille2001ABF,LelievreRoussetStoltz2007ParallelAdaptive,FuShaoChipotCai2016EABF,BarducciBussiParrinello2008WTM,FuEtAl2018MetaEABF,FuShaoCaiChipot2019WTMEABF}.
For NANMA, 8 WTM-eABF replicas supply 10~ns of training frames each, saved every 5~fs,
and the CZAR weights. For
S$_{\mathrm{N}}$2, 64 WTM-eABF replicas give 70~ps of frames each, saved every 2.5~fs.

For the velocity scans of Fig.~\ref{fig:sn2}(d) and of the SM Sec.~S7~B, we fix three configurations of the barrier set, with
configurational committors from shooting nearest to 0.5, 0.25 and 0.75, and two Maxwell velocities per configuration. In the mass-weighted velocity $(\beta M)^{1/2}\vv$, with the diagonal mass matrix $M$ of the atoms, we set the component along the mass-weighted gradient of $\xi$ to $-3$ to $+3$ and keep the orthogonal components, so that $\dot\xi$ takes $-3$ to $+3$ times its thermal standard deviation at $\xx$. We shoot
32 trajectories from each phase point, and 64 at the configuration of Fig.~\ref{fig:sn2}(d).

\paragraph*{Appendix B: Model systems}Against shooting with 1024 trajectories per test phase point
(SM, Sec.~S5\,A), the PSCN trained with the stopped residual has RMSEs of 0.035--0.038 (MB) and
0.020--0.024 (TW) over three seeds, the VCN 0.214--0.215 and 0.193--0.197, and the
position-only residual, a network of the configuration trained with the stopped residual,
0.219--0.222 and 0.199--0.200, so the gain comes from the velocity inputs (SM, Sec.~S5\,B). On six
opposite-velocity pairs at $u=\mp2$ (SM, Sec.~S5\,A), the lower bound for velocity-even predictors
is 0.355 (MB) and 0.323 (TW), and the PSCN has 0.025--0.032 and 0.016--0.025. The VCN with velocity
inputs, a network of the phase point trained on the VCN objective $\mathcal{I}_1$, has RMSEs near
this bound, 0.360--0.368 and 0.314--0.329, and an odd part of RMS 0.004 to 0.014 (SM, Sec.~S5\,B),
so the obstruction persists with these inputs. With the bias-force correction, networks trained by TD learning on WTM-eABF, eABF or static-bias frames have RMSEs of 0.059--0.061 (MB) and
0.031--0.033 (TW) against dense shooting references, and 0.27--0.28 and 0.15--0.17 without the
correction (SM, Sec.~S5\,C). The arrows of Fig.~\ref{fig:systems}(a,b) point along
$(1,-1)/\sqrt2$ (MB) and $x$ (TW).
\end{document}